\documentclass[10pt,letterpaper]{article}

\usepackage[top=0.95in,bottom=0.95in,left=1.0in,right=1.0in]{geometry}
\usepackage[sc]{mathpazo}

\usepackage[T1]{fontenc}
\usepackage{microtype}
\usepackage{amsmath,amssymb,amsthm}
\usepackage{booktabs}
\usepackage{graphicx}
\usepackage{xcolor}
\usepackage[font=small,labelfont=bf,labelsep=period,skip=6pt]{caption}
\usepackage{fancyhdr}
\usepackage{natbib}
\usepackage{hyperref}

\definecolor{accent}{RGB}{24,64,122}
\definecolor{rulegray}{RGB}{180,188,200}

\hypersetup{
  colorlinks=true,
  linkcolor=accent,
  citecolor=accent,
  urlcolor=accent,
  pdftitle={Finite-Sample Limits of Clone-Invariant Game-Theoretic AI Evaluation},
  pdfauthor={Daisuke Hirota}
}

\renewcommand{\headrulewidth}{0.4pt}
\renewcommand{\headrule}{\hbox to\headwidth{\color{rulegray}\leaders\hrule height \headrulewidth\hfill}}

\newtheoremstyle{enformal}%
  {8pt}{8pt}{\itshape}{}{\bfseries}{.}{0.55em}%
  {\thmname{#1}\thmnumber{\,#2}\thmnote{\ (#3)}}
\theoremstyle{enformal}
\newtheorem{theorem}{Theorem}
\newtheorem{proposition}{Proposition}
\newtheorem{corollary}{Corollary}

\newcommand{\PP}{\mathbb{P}}
\newcommand{\EE}{\mathbb{E}}
\newcommand{\RR}{\mathbb{R}}
\newcommand{\Unif}{\mathrm{Unif}}
\newcommand{\KL}{\mathrm{KL}}
\newcommand{\TV}{\mathrm{TV}}
\newcommand{\SE}{\mathrm{SE}}
\newcommand{\diag}{\mathrm{diag}}

\begin{document}
\thispagestyle{plain}

\noindent{\color{accent}\rule{\linewidth}{1.4pt}}
\vspace{9pt}
\begin{center}
  {\LARGE\bfseries Finite-Sample Limits of Clone-Invariant\\[3pt]
  Game-Theoretic AI Evaluation}\\[10pt]
  {\large Daisuke Hirota}\\[4pt]
  {\small\url{https://github.com/anmo-fish/finite-sample-clone-invariance}}
\end{center}
\vspace{2pt}
\noindent{\color{rulegray}\rule{\linewidth}{0.6pt}}
\vspace{4pt}

\begin{abstract}
Game-theoretic evaluation methods such as Deviation Ratings and equilibrium selection via Affinity Entropy have been proposed as clone-invariant alternatives to manipulation-prone Elo and Bradley--Terry leaderboards.
We show that exact clone invariance under complete information does not imply statistical clone robustness under finite-sample noise.
Theoretically, even on symmetric two-player zero-sum games with a unique minimax strategy, equilibrium ratings fail uniform continuity, ruling out uniformly consistent point estimation even for three fixed models, and any point estimator distinguishing noisy clones from a genuine challenger under i.i.d.\ pairwise comparisons faces an information-theoretic sample-size lower bound.
Empirically, partitioning the real battle logs of the rank-2 model on Chatbot Arena 55k into disjoint aliases without synthetic noise flips Deviation Ratings in up to $98.5\%$ of trials while leaving Bradley--Terry virtually unchanged, and comparisons across LiveBench, Arena-Hard, and Atari clarify the empirical boundary between unstable and stable regimes.
Finally, we show that simple constraint relaxation and kernel-bandwidth adjustments fail to overcome the low-SNR barrier, motivating evaluation designs beyond point estimation from a single payoff matrix.
\end{abstract}

\noindent{\color{rulegray}\rule{\linewidth}{0.5pt}}
\vspace{4pt}

\section{Introduction}

Public LLM leaderboards such as Chatbot Arena \citep{chiang2024chatbot} aggregate pairwise comparisons via Bradley--Terry \citep{bradley1952rank} or Elo \citep{elo1978rating}.
Recent work demonstrated that Bradley--Terry leaderboards can be manipulated by up to 15--20 ranks individually and up to 45 ranks in combination through strategic voting, strategic prompting, or strategic model nomination \citep{fleisig2026leaderboard}.
Game-theoretic evaluation methods that satisfy \emph{clone invariance} offer a prominent alternative \citep{balduzzi2018reevaluating,marris2025deviation,liu2025reevaluating,khalaf2026robust}: because equilibria automatically ignore duplicated strategies, they aim to prevent redundancy stuffing structurally.

This framework grew out of reinforcement learning benchmarks such as Atari and OpenSpiel, where large rollout counts keep measurement error small and top specialists differ sharply in capability (a high-SNR regime).
LLM evaluation changes both conditions.
Win-rate margins among frontier LLMs shrink to a few percentage points, while evaluation budgets keep sample sizes small.
In this low-SNR regime, registering the same model under multiple aliases assigns independent subsets of opponents and battle outcomes, introducing independent sampling error even for identical models.
In practice, near-clones (such as checkpoints differing by date or temperature, or paraphrased prompts) also arise routinely.
Table~\ref{tab:arena_trace} illustrates the resulting instability on a real Chatbot Arena clique.

\begin{figure}[tbp]
\centering
\includegraphics[width=0.98\textwidth]{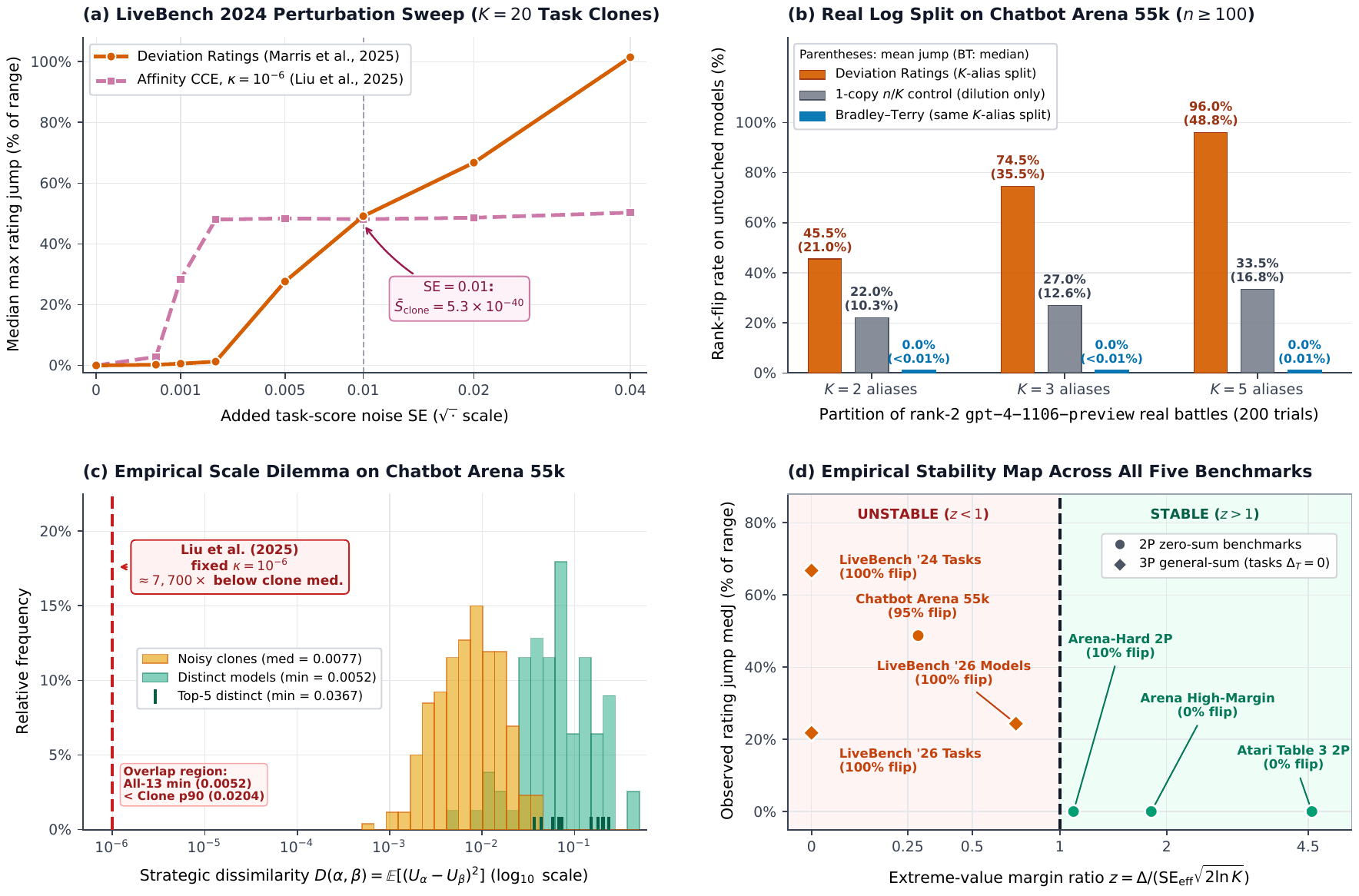}
\caption{Finite-sample limits of clone-invariant AI evaluation across five benchmarks. (a)~LiveBench 2024 ($K=20$ adversarial task clones): exact Deviation Ratings and fixed-bandwidth Affinity CCE ($\kappa=10^{-6}$) are invariant at $\SE=0$, but for $\SE=0.005$--$0.02$ Deviation Ratings jumps $28$--$67\%$ (reaching $101.4\%$ at $\SE=0.04$) while fixed Affinity jumps to $28.3\%$ already at $\SE=0.001$ and saturates at $48$--$50\%$. (b)~Zero-synthetic-noise real log split on Chatbot Arena 55k ($n\ge 100$ clique, 200 trials): partitioning rank-2 \texttt{gpt-4-1106-preview} into $K=2,3,5$ aliases flips Deviation Ratings in $45.5\%$, $74.5\%$, and $96.0\%$ of trials (mean shift $21.0$--$48.8\%$), $2.0$--$2.9\times$ above the single-model $n/K$ dilution control, while Bradley--Terry stays at $0.0\%$ flips (median shift $<0.015\%$). (c)~Empirical scale dilemma on Arena 55k: median noisy-clone dissimilarity lies $\sim 7{,}700\times$ above $\kappa=10^{-6}$ while overlapping distinct models. (d)~Empirical stability map across all five benchmarks along the asymptotic extreme-value ratio $z = \Delta / (\SE_{\mathrm{eff}}\sqrt{2\ln K})$ (plotted on a $\log(1+2.5z)$ horizontal scale).}
\label{fig:benchmarks}
\end{figure}

We make three claims:
\begin{enumerate}
  \item \textbf{Non-uniform continuity and finite-sample minimax lower bounds (Section~\ref{sec:theory}).} Even on symmetric two-player zero-sum games with a unique minimax strategy, equilibrium ratings are not uniformly continuous (ruling out uniform consistency even for three fixed models), and clones amplify this discontinuity through extreme-value effects. Under i.i.d.\ equal-$n$ Gaussian or exact trinomial comparisons with ties, any point estimator faces an information-theoretic sample-size lower bound.
  \item \textbf{Empirical evaluation across five public benchmarks (Section~\ref{sec:experiments}).} Real three-outcome battle-log splits (zero synthetic noise, paired with a single-model sample-reduction control) and trinomial clone injections on Chatbot Arena 55k, together with LiveBench 2024 and 2026, show large rating shifts in clone-invariant methods, in contrast to high-margin Atari Table~3 and near-boundary Arena-Hard v0.1 (Figure~\ref{fig:benchmarks}).
  \item \textbf{Limits of relaxation-based mitigations and design implications (Section~\ref{sec:mitigations}).} Naive LCB plus Shannon relaxation backfires, and variance-scaled kernel and $\epsilon$-CCE adjustments suffer simultaneous over-smoothing and dual collapse in the high-noise LiveBench 50-question binomial limit. We clarify the design requirements and application order needed to move beyond point estimation from a single payoff matrix.
\end{enumerate}

\begin{table}[tbp]
\centering
\caption{Instability of a unique equilibrium on Chatbot Arena 55k (representative trial, 9 of 13 models shown; exact three-outcome trinomial model). Starting from the Top-13 complete clique ($n_{ab} \ge 15$, unique strict pure equilibrium $q(\texttt{gpt-4-0125-preview})=1.000$), adding $K=5$ trinomial noisy copies of rank-2 \texttt{gpt-4-1106-preview} ($n=134$ vs.\ rank-1) in Trial~5 splits the equilibrium support across five strategies including added copies (\texttt{gpt-4-1106-preview} $0.343$, \texttt{gpt-4-0125-preview} $0.246$, \texttt{clone\_1} $0.029$, \texttt{clone\_2} $0.068$, \texttt{clone\_5} $0.314$). Ratings $r_{\mathrm{dev}} \le 0$ are deviation gains ($0$ is top; more negative values are worse). Untouched models, including those with $100$--$156$ battles against rank-1, shift broadly.}
\label{tab:arena_trace}
\footnotesize
\setlength{\tabcolsep}{4.5pt}
\begin{tabular}{@{}lrrrrr@{}}
\toprule
Model & Battles vs.\ \#1 & Rank (pre $\to$ post) & $r_{\mathrm{dev}}$ (pre) & $r_{\mathrm{dev}}$ (post) & Shift (\% range) \\
\midrule
\texttt{gpt-4-0125-preview} & --- & 1 $\to$ 1 (tie) & $0.0000$ & $0.0000$ & $+0.0\%$ \\
\texttt{gpt-4-1106-preview} (cloned) & 134 & 2 $\to$ 1 (tie) & $-0.0373$ & $0.0000$ & $+4.5\%$ \\
\texttt{gemini-pro-dev-api} & 27 & 3 $\to$ 4 & $-0.1111$ & $-0.2368$ & $-15.2\%$ \\
\texttt{gpt-4-0314} & 17 & 4 $\to$ 5 & $-0.1176$ & $-0.2790$ & $-19.5\%$ \\
\texttt{vicuna-33b} & 21 & 5 $\to$ 7 & $-0.1905$ & $-0.3711$ & $-21.9\%$ \\
\texttt{gpt-4-0613} & 140 & 6 $\to$ 3 & $-0.2429$ & $-0.2304$ & $+1.5\%$ \\
\texttt{gpt-3.5-turbo-0613} & 100 & 7 $\to$ 9 & $-0.2900$ & $-0.4124$ & $-14.8\%$ \\
\texttt{mistral-medium} & 156 & 8 $\to$ 6 & $-0.3333$ & $-0.3179$ & $+1.9\%$ \\
\texttt{claude-instant-1} & 23 & 13 $\to$ 11 & $-0.8261$ & $-0.4505$ & $+45.5\%$ \\
\bottomrule
\end{tabular}
\end{table}

\section{Definitions and Solver Verification}
\label{sec:methods}

Consider a $P$-player normal-form game with finite action sets $\mathcal{A}_i$ ($i \in \{1,\dots,P\}$), joint action space $\mathcal{A} = \prod_{i=1}^P \mathcal{A}_i$, and payoffs $G_i : \mathcal{A} \to \RR$.
For a joint distribution $\mu \in \mathcal{P}(\mathcal{A})$, player $i$'s deviation gain to action $a'_i$ is
\begin{equation}
\label{eq:devgain}
\delta_i^\mu(a'_i) = \sum_{a \in \mathcal{A}} \mu(a)\,\big[G_i(a'_i, a_{-i}) - G_i(a)\big],
\end{equation}
and $\mu$ is an $\epsilon$-coarse correlated equilibrium ($\epsilon$-CCE) if $\delta_i^\mu(a'_i) \le \epsilon$ for all $i, a'_i$.
Every equilibrium rating method studied here assigns each action the scalar rating
\begin{equation}
\label{eq:rating}
r_i(a'_i) = \delta_i^{\mu^*}(a'_i)
\end{equation}
for its selected equilibrium $\mu^*$.
Under a $0$-CCE, $r_i(a'_i) \le 0$ for all actions.
In two-player (2P) zero-sum games, actions in the equilibrium support achieve the maximum value $0$; in general-sum $0$-CCEs, supported actions can still have $r_i(a'_i) < 0$.
In symmetric 2P zero-sum tournaments ($G_1 = U = -U^\top$ on $m$ actions), we abbreviate $r(a) := r_1(a)$.

\subsection{Deviation Ratings}
Algorithm~1 of \citet{marris2025deviation} iteratively solves linear programs minimizing the maximum deviation gain~\eqref{eq:devgain} over unfixed actions and freezes constraints with positive dual variables to obtain unique ratings $r_i^{\mathrm{CCE}}(a'_i)$:
\[
\min_{\mu \in \mathcal{P}(\mathcal{A})} \;\max_{i,\, a'_i \in \mathcal{A}_i \setminus \hat{\mathcal{A}}_i} \delta_i^\mu(a'_i)
\qquad \text{s.t.} \qquad
\delta_i^\mu(a'_i) = r_i^{\mathrm{CCE}}(a'_i) \;\;\forall i,\, a'_i \in \hat{\mathcal{A}}_i.
\]
In a symmetric 2P zero-sum game with a \emph{unique minimax strategy $q^*$}, Maximal Lotteries \citep{fishburn1984probabilistic,brandl2016consistent} selects $q^*$, and both Deviation Ratings and Nash Averaging \citep{balduzzi2018reevaluating} return the same scalar rating vector $r^{\mathrm{CCE}}(a) = (Uq^*)_a$ (when multiple equilibria exist, tie-breaking rules can produce different ratings).
For an $m \times L$ model-by-task score table $T(a, \ell)$, the symmetric three-player (3P) general-sum game is defined by $G_A(a_A, a_B, \ell) = T(a_A, \ell) - T(a_B, \ell)$, $G_B = -G_A$, and $G_T = |G_A|$.

\subsection{Affinity Entropy Equilibrium Ratings}
Because standard Shannon maximum-entropy selection breaks clone invariance under multiple equilibria, \citet{liu2025reevaluating} compute marginal targets $t_i = \arg\max_{x \in \mathcal{P}(\mathcal{A}_i)} H_a(x)$, form the product target $t = \prod_{i=1}^P t_i$, solve the dual problem over multipliers $\lambda \ge 0$ to minimize $\KL(\mu \,\|\, t)$ over $\epsilon$-CCEs $\mu^*$ (Appendix~A, Eq.~(8) of \citealt{liu2025reevaluating}), and evaluate $r_i(a'_i) = \delta_i^{\mu^*}(a'_i)$ via~\eqref{eq:rating} (abbreviated as Affinity CCE below).
For the standard quadratic Affinity Entropy (order~1),
\begin{equation}
\label{eq:affinity}
\begin{aligned}
H_a(x) &= 1 - \big\|S^{(i)}\Lambda^{-1} x\big\|_2^2, \qquad
S^{(i)}_{\alpha\beta} = \exp\!\left(-\frac{D^{(i)}_{\alpha\beta}}{\kappa}\right), \\
D^{(i)}_{\alpha\beta} &= \EE_{a \sim \Unif(\mathcal{A})}\!\Big[\big(G_i(\alpha, a_{-i}) - G_i(\beta, a_{-i})\big)^2\Big],
\end{aligned}
\end{equation}
where $\Lambda = \diag(\|S^{(i)}_{\cdot, j}\|_2)$.
Appendix~F.2 of \citet{liu2025reevaluating} fixes the kernel variance at $10^{-6}$.
Because the denominator $\kappa$ can be read as either $10^{-6}$ or $4 \times 10^{-6}$, we test both in Section~\ref{sec:experiments}.

\subsection{Solver Verification}
On the $20 \times 53$ Atari Table~3 of \citet{marris2025deviation}, our Algorithm~1 implementation reproduces Figure~4b exactly (2P top-4 tie, 3P top-3 tie, and \texttt{human} moving from Uniform rank~18 to 3P Deviation rank~7).
On LiveBench 2024, adding $K=20$ exact zero-noise copies of the adversarial task shifts Uniform mean by $114.0\%$, while both Deviation Ratings and Affinity Entropy CCE shift by $0.0\%$ (in general multiplayer games, duplicating another player's actions can still alter the uniform-measure distance $D^{(i)}$).

\section{Theoretical Analysis: Non-Uniform Continuity and Finite-Sample Minimax Lower Bounds}
\label{sec:theory}

\citet[Sec.~4.2 and App.~F.5]{liu2025reevaluating} noted that exact clone-invariance guarantees break down under approximately redundant prompts, but reported mild empirical degradation.
\citet{khalaf2026robust} addressed robustness of Maximal Lotteries to preference heterogeneity (distribution shifts across annotator subpopulations).
Here we focus not on multiple-equilibrium tie-breaking, but on \emph{finite-sample estimation of a single true payoff matrix}, and show that even inside the set of games with unique minimax strategies, degradation need not be mild and hits an estimator-independent information-theoretic barrier when targeting exact equilibrium ratings as point estimands.

\subsection{Non-Uniform Continuity and Impossibility of Uniform Consistency for \texorpdfstring{$m=3$}{m=3}}

\begin{proposition}[Non-uniform continuity on unique-equilibrium games]
\label{prop:nonunif}
For any constants $M, c > 0$ and any $\eta > 0$, the symmetric 2P zero-sum games on $\{0, 1, 2\}$ given by
\[
U_\eta^{+} = \begin{pmatrix} 0 & +\eta & M \\ -\eta & 0 & -c \\ -M & c & 0 \end{pmatrix}, \qquad
U_\eta^{-} = \begin{pmatrix} 0 & -\eta & M \\ +\eta & 0 & -c \\ -M & c & 0 \end{pmatrix}
\]
each have a unique minimax strategy ($e_0$ for $U_\eta^{+}$, and $q^- = \frac{1}{M+c+\eta}(c, M, \eta)$ for $U_\eta^{-}$).
Yet $\|U_\eta^{+} - U_\eta^{-}\|_\infty = 2\eta \to 0$, while model $2$'s true Deviation Rating satisfies $r_{U_\eta^+}(2) = -M$ and $r_{U_\eta^-}(2) = 0$, so $|r_{U_\eta^+}(2) - r_{U_\eta^-}(2)| = M$ for every $\eta > 0$.
\end{proposition}

Although ratings are locally continuous at each individual unique-equilibrium game, they fail to be \emph{uniformly continuous} over the class of unique-equilibrium games.
Model~$2$'s own payoff row $(-M, c, 0)$ never changes, yet an arbitrarily small sign flip between models~$0$ and~$1$ moves model~$2$'s rating by $M$.
Let $0 < M, c \le B_U$, and let $\mathcal{U}_3(B_U)$ denote the class of $3\times 3$ skew-symmetric games with a unique minimax strategy and $\|U\|_\infty \le B_U$ (with $B_U = s := 1 - \pi_0$ in the trinomial model below).
For any fixed finite sample size $n$ (Gaussian or trinomial observations), sending $\eta \downarrow 0$ drives the total variation distance between the two observation laws to $0$, giving:

\begin{corollary}[No uniform consistency even for three fixed models]
\label{cor:fixed3}
For every finite $n$, the minimax estimation error over all measurable estimators $\widehat{R}_2$ satisfies
\[
\inf_{\widehat{R}_2} \sup_{U \in \mathcal{U}_3(B_U)} \PP_U\!\left(|\widehat{R}_2 - r_U(2)| \ge \frac{M}{2}\right) \ge \frac{1}{2}.
\]
\end{corollary}

\subsection{Minimax Lower Bounds under Gaussian and Exact Trinomial Observations}

Consider an unknown skew-symmetric tournament matrix $U \in \RR^{m\times m}$.
We observe $n$ i.i.d.\ comparisons per pair $a < b$, independently across pairs, under either:
(a) the \textbf{Gaussian model}, $\widehat{U}_{ab} \sim \mathcal{N}(U_{ab}, \SE^2)$ with $\SE := \sigma/\sqrt{n}$; or
(b) the \textbf{exact trinomial model}, with common tie probability $\pi_0 \in [0, 1)$, non-tie probability $s := 1 - \pi_0 \in (0, 1]$, and win/tie/loss probabilities $p_W = (s+U_{ab})/2$, $p_{\mathrm{tie}} = \pi_0$, $p_L = (s-U_{ab})/2$ ($\pi_0=0, s=1$ is the tie-free binomial model).
Fix constants $M, c, \Delta, \Delta' > 0$ (with $M, c \le s$ and $\Delta, \Delta' < s$ in the trinomial model) and an integer $K \ge 2$.
On $m = K+2$ models $\{0, 2, 1^{(1)}, \dots, 1^{(K)}\}$, compare two hypotheses:
\begin{itemize}
  \item \textbf{$H_0$ ($K$ noisy clones of a weaker model):} model~$0$ beats model~$2$ by $+M$ and every copy $1^{(k)}$ by $+\Delta$; model~$2$ beats every copy by $+c$; copies tie each other ($0$).
  \item \textbf{$H_1$ ($K-1$ clones plus one genuine challenger):} a uniformly random index $k^* \in \{1,\dots,K\}$ beats model~$0$ by $+\Delta'$ ($U_{0, 1^{(k^*)}} = -\Delta'$); all other entries match $H_0$.
\end{itemize}

\begin{theorem}[Minimax lower bound under unique equilibria]
\label{thm:minimax}
$H_0$ has a unique strict pure Nash equilibrium $q^{(0)} = e_0$, and every realization $H_{1,k^*}$ has a unique \emph{quasi-strict} mixed Nash equilibrium $q^{(1)}$ whose off-support payoffs are strictly negative.
Although the joint $0$-CCE distribution $\mu$ is not unique in $H_{1,k^*}$ (both $q^{(1)} \otimes q^{(1)}$ and $\diag(q^{(1)})$ are $0$-CCEs), every $0$-CCE shares the unique minimax marginal $q^{(1)}$ and yields the unique CCE Deviation Rating, with $r_{H_0}(2) = -M$ and $r_{H_{1,k^*}}(2) = 0$.
For \emph{any} measurable estimator $\widehat{R}_2$ taking the full raw comparison sequences across all pairs (for which $\widehat{U}$ is sufficient in the Gaussian model and the pairwise win/tie/loss counts $(W_{ab}, T_{ab}, L_{ab})$ are sufficient in the trinomial model), the mixture $H_1$ (and hence the worst instance $\max_{k^*} \PP_{H_{1,k^*}}$) satisfies
\begin{equation}
\label{eq:lecam}
\max\Big\{\,\PP_{H_0}\big(|\widehat{R}_2 + M| \ge \tfrac{M}{2}\big),\;\; \PP_{H_1}\big(|\widehat{R}_2| \ge \tfrac{M}{2}\big)\,\Big\}
\;\ge\; \frac{1}{2}\!\left(1 - \frac{1}{2}\sqrt{\chi^2(P_1 \,\|\, P_0)}\right),
\end{equation}
where the exact $\chi^2$ divergences are
\begin{equation}
\label{eq:chi2}
\begin{aligned}
\chi^2_{\mathrm{Gauss}}(P_1 \,\|\, P_0) &= \frac{1}{K}\!\left(\exp\!\left(\frac{n(\Delta+\Delta')^2}{\sigma^2}\right) - 1\right), \\
\chi^2_{\mathrm{Tri}}(P_1 \,\|\, P_0) &= \frac{1}{K}\!\left[\left(1 + \frac{s(\Delta+\Delta')^2}{s^2 - \Delta^2}\right)^n - 1\right].
\end{aligned}
\end{equation}
In particular, for any $\delta_0 \in (0, 1)$, whenever $n \le \frac{\sigma^2(1-\delta_0)\ln K}{(\Delta+\Delta')^2}$ (Gaussian) or $n \le \frac{(1-\delta_0)\ln K}{\ln\big(1 + s(\Delta+\Delta')^2/(s^2-\Delta^2)\big)}$ (trinomial; in particular, whenever $n \le \frac{(s^2-\Delta^2)(1-\delta_0)\ln K}{s(\Delta+\Delta')^2}$), the lower bound on worst-case error probability ($\ge M/2$) approaches $1/2$ as $K \to \infty$.
Under symmetric margins $\Delta' = \Theta(\Delta)$, this requires $n = \Omega\big(\frac{\sigma^2}{\Delta^2}\ln K\big)$ in the Gaussian model and $n = \Omega\big(\frac{s^2-\Delta^2}{s\Delta^2}\ln K\big)$ in the trinomial model.
\end{theorem}

\begin{proof}
\emph{Unique minimax strategy and CCE ratings.}
Under $H_0$, $q^{(0)} = e_0$ is the unique best response and $r_{H_0}(2) = -M$.
Under $H_{1,k^*}$, the $3 \times 3$ skew-symmetric submatrix on $\{0, 1^{(k^*)}, 2\}$ has a one-dimensional kernel, so the unique probability vector on its support is
\[
q^{(1)}_0 = \frac{c}{M + c + \Delta'}, \qquad
q^{(1)}_{1^{(k^*)}} = \frac{M}{M + c + \Delta'}, \qquad
q^{(1)}_2 = \frac{\Delta'}{M + c + \Delta'},
\]
satisfying $(Uq^{(1)})_0 = (Uq^{(1)})_{1^{(k^*)}} = (Uq^{(1)})_2 = 0$.
Every off-support copy $k \neq k^*$ receives
\[
(Uq^{(1)})_{1^{(k)}} = -\Delta q^{(1)}_0 - c q^{(1)}_2 = \frac{-c(\Delta+\Delta')}{M+c+\Delta'} < 0.
\]
Hence $q^{(1)}$ is the unique quasi-strict Nash equilibrium (and common marginal of all $0$-CCEs), giving $r_{H_{1,k^*}}(2) = 0$.

\emph{$\chi^2$ divergence and Le Cam bound.}
Let $P_0$ be the law under $H_0$ and $P_1 = \frac{1}{K}\sum_{k=1}^K P_{1,k}$ the mixture under $H_1$.
The laws differ only on the $K$ independent coordinates corresponding to pairs $(1^{(k)}, 0)$, so cross terms ($j \neq k$) equal $1$ and $\chi^2(P_1 \,\|\, P_0) = \frac{1}{K}\big(\EE_{P_0}[(dP_{1,1}/dP_0)^2] - 1\big)$ \citep{ingster1997some,tsybakov2009introduction}.
In the Gaussian model, $\EE_{P_0}[(dP_{1,1}/dP_0)^2] = \exp(n(\Delta+\Delta')^2/\sigma^2)$.
In the trinomial model, the single-trial second moment of the likelihood ratio is
\[
\pi_0 + \frac{(s+\Delta')^2}{2(s-\Delta)} + \frac{(s-\Delta')^2}{2(s+\Delta)} = (1-s) + s + \frac{s(\Delta+\Delta')^2}{s^2-\Delta^2} = 1 + \frac{s(\Delta+\Delta')^2}{s^2-\Delta^2};
\]
raising to the $n$-th power over $n$ independent trials yields~\eqref{eq:chi2}.
Applying $\TV(P_0, P_1) \le \frac{1}{2}\sqrt{\chi^2(P_1 \,\|\, P_0)}$ and Le Cam's two-point method to the disjoint events $\{|\widehat{R}_2+M| < M/2\}$ and $\{|\widehat{R}_2| < M/2\}$ gives~\eqref{eq:lecam}.
\end{proof}

\begin{corollary}[Fixed-budget scaling]
\label{cor:budget}
If a fixed total budget $B_{\mathrm{tot}}$ for comparisons against the leader is split uniformly and non-adaptively across $K$ candidates ($n = B_{\mathrm{tot}}/K$), Theorem~\ref{thm:minimax} requires $B_{\mathrm{tot}} = \Omega\big(\frac{\sigma^2 K \ln K}{(\Delta+\Delta')^2}\big)$ in the Gaussian model and $B_{\mathrm{tot}} = \Omega\big(\frac{(s^2-\Delta^2)K\ln K}{s(\Delta+\Delta')^2}\big)$ in the trinomial model.
\end{corollary}

\paragraph{Continuity of game value vs.\ discontinuity of public rankings.}
In the same construction, the unique equilibrium distribution $q^*$ itself jumps in total variation distance by $\|q^{(0)} - q^{(1)}\|_{\TV} = \frac{M+\Delta'}{M+c+\Delta'} > \frac{M}{M+c}$, so any point estimator $\widehat{q}$ faces the same minimax lower bound~\eqref{eq:lecam} at error threshold $\frac{M}{2(M+c)}$.
By contrast, the \emph{exploitability} (game value loss) of playing the wrong equilibrium is continuous: playing $q^{(1)}$ in $H_0$ incurs exploitability $\max_a (U_{H_0}q^{(1)})_a = \frac{M(\Delta+\Delta')}{M+c+\Delta'}$, and playing $q^{(0)}$ in $H_{1,k^*}$ incurs $\Delta'$, both $O(\Delta+\Delta')$.
Thus, \emph{model selection (optimizing game value) is statistically continuous, while public leaderboards, which require identifying the equilibrium support $q^*$ and recovering scalar ratings $r_U$, face an $\Omega(1)$ statistical discontinuity}.

\paragraph{Scope and constants.}
The core mechanism is non-uniform continuity of unique-equilibrium ratings near ties (Proposition~\ref{prop:nonunif}, Corollary~\ref{cor:fixed3}), which $K$ clones amplify through multiple-comparison extremes ($\ln K$ per pair, and $K\ln K$ under a non-adaptive fixed budget by Corollary~\ref{cor:budget}).
Theorem~\ref{thm:minimax} applies equally to $K$ distinct near-tied models.
In the Gaussian model (as well as trinomial regimes with $\Delta$ bounded away from $s$), a union bound on a threshold test over $\max_k \widehat{U}_{1^{(k)},0}$ gives a matching $O\big(\frac{\ln K}{(\Delta+\Delta')^2}\big)$ two-point upper bound when parameters are known.
Because Theorem~\ref{thm:minimax} holds for any estimator of the raw i.i.d.\ comparison sequences, inspecting raw outcomes within the same i.i.d.\ model cannot bypass it; doing so requires information outside the model (shared-prompt correlations or provenance deduplication), extra samples on near-boundary pairs (for practical ordering under clones, see Section~\ref{sec:design}), or changing the estimand to a continuous regularized quantity.
Theorem~\ref{thm:minimax} directly covers symmetric 2P zero-sum games, while Section~\ref{sec:livebench} tests 3P general-sum games empirically.
Note also that the second-moment threshold in~\eqref{eq:chi2} differs by the standard factor of $2$ from the sharp sparse-Gaussian detection boundary, and differs by a constant factor from the plug-in extreme-value scale $z := \Delta/(\SE\sqrt{2\ln K})=1$ ($n = \frac{2\sigma^2\ln K}{\Delta^2}$) in Proposition~\ref{prop:plugin}.

\subsection{Plug-in Collapse, Shrinkage Invariance, and Fixed-Kernel Degeneration}

\begin{proposition}[Plug-in collapse and failure of symmetric shrinkage]
\label{prop:plugin}
Under $H_0$ ($K \ge 2$):
\begin{enumerate}
  \item \textbf{Plug-in Deviation Ratings / Nash Averaging.} Suppose pairs involving model~$2$ retain their signs ($\widehat{U}_{0,2} > 0$ and $\widehat{U}_{2,1^{(k)}} > 0$ for all $k$), or that noise affects only comparisons between model~$0$ and the copies. As soon as $\max_{1\le k \le K} \widehat{U}_{1^{(k)},0} > 0$ (which occurs with probability $1 - \Phi(\Delta/\SE)^K$ under Gaussian noise, with asymptotic scale $z = \Delta/(\SE\sqrt{2\ln K}) = 1$), model~$0$ ceases to be a Condorcet winner ($q_0 < 1$) and $r^{\mathrm{CCE}}(2) = -\widehat{U}_{0,2} q_0 + \sum_k \widehat{U}_{2,1^{(k)}} q_{1^{(k)}}$ rises strictly above $-\widehat{U}_{0,2}$. In particular, when $\widehat{U}_{0,2}=M$, $\widehat{U}_{2,1^{(k)}}=c$, and copy-vs-copy entries are $0$, $r^{\mathrm{CCE}}(2)$ jumps discontinuously from $-M$ to $0$.
  \item \textbf{Failure of symmetric positive shrinkage.} Scaling each pair by symmetric factors $\gamma_{ab} = \gamma_{ba} \in (0, 1)$ to form $\tilde{U}_{ab} = \gamma_{ab}\widehat{U}_{ab}$ preserves skew-symmetry and all signs, so any copy crossing $0$ still breaks the Condorcet winner. Conversely, rounding margins below a threshold $\tau$ to exact $0$ pushes maximum-entropy Nash Averaging into the multiple-equilibrium discontinuity at ties, and introduces threshold discontinuities at $\pm\tau$ in Deviation Ratings while erasing genuine challengers with $\Delta' < \tau$.
\end{enumerate}
\end{proposition}

\begin{proposition}[Degeneration of fixed-bandwidth Affinity Entropy]
\label{prop:affinity}
Let $\alpha, \beta$ be independent unbiased noisy evaluations of the same strategy with entrywise variance $v = \SE^2$.
In symmetric 2P zero-sum games, $m-2$ other opponents contribute $2v$ each, giving $\EE[D_{\alpha\beta}] = 2v(1 - 1/m)$ with a mutual match (or $2v(1-2/m)$ if $\widehat{U}_{\alpha\beta}=0$; against a noiseless reference, $v$ with a mutual match and $v(1-2/m)$ without).
In the 3P model-task game, model dissimilarity $D^{(A)}$ has expectation $2v$ between independent clones ($v$ against a noiseless reference), while folded task payoffs $G_T = |T_A - T_B|$ satisfy $\EE[D^{(T)}] \le 2v$ against a reference and $\le 4v$ between independent clones.
As $\min_{\alpha \neq \beta} D_{\alpha\beta}/\kappa \to \infty$ (for large $\rho := \SE^2/\kappa$), all off-diagonal kernel entries $S_{\alpha\beta} = \exp(-D_{\alpha\beta}/\kappa)$ vanish, $H_a(x)$ converges to $1 - \|x\|_2^2$ with uniform maximizer $t_i = \Unif$, and wherever multiple equilibria exist (such as 3P general-sum games or relaxed $\epsilon$-CCEs), $\min \KL(\mu \,\|\, t)$ degenerates to standard Shannon maximum-entropy selection without clone invariance.
\end{proposition}

\section{Empirical Evaluation Across Five Public Benchmarks}
\label{sec:experiments}

Across all experiments (Section~\ref{sec:methods} solvers), we compare baseline ratings $r^{(0)}$ on the original models against perturbed ratings $r^{(K)}$ on the same models using: (i)~\textbf{rank-flip rate (flip)}, the fraction of trials in which any Top-10 pair with baseline gap $> 10^{-4}$ reverses order; and (ii)~\textbf{normalized maximum rating jump (medJ / meanJ / maxJ)}, the median, mean, and maximum of $\max_a |r^{(K)}(a) - r^{(0)}(a)| / (\max r^{(0)} - \min r^{(0)})$.
All numbers are computed from a single frozen JSON generated by our unified reproduction script (\texttt{run\_experiments.py}), available at \url{https://github.com/anmo-fish/finite-sample-clone-invariance}.

\subsection{Chatbot Arena 55k: Real Three-Outcome Log Splits and Trinomial Clones}

The dataset \texttt{lmarena-ai/arena-human-preference-55k} (64 models, 57,477 human battles) contains $30.9\%$ ties (17,761 battles), making each battle a three-outcome observation in $\{+1, 0, -1\}$.
Preserving exact win/tie/loss counts and greedily selecting models in descending order of full-dataset Bradley--Terry score (ties counted as $0.5$ wins, $L_2$ regularization $10^{-4}$), we extract two complete cliques: a \textbf{High-N 6-model clique} (all pairs $n \ge 100$, median $187.0$, tie rate $29.1\%$, median trinomial $\SE = 0.0610$) and a \textbf{Top-13 complete clique} (total battles $\ge 1{,}000$, all pairs $n \ge 15$, median $121.5$, tie rate $30.8\%$, median trinomial $\SE = 0.0741$).
Both cliques have a unique pure Nash equilibrium placing weight $q = 1.000$ on \texttt{gpt-4-0125-preview}.

\paragraph{Zero-clone natural trinomial resampling.}
Resampling each pair of the Top-13 clique from its empirical $\mathrm{Multinomial}(n_{ab}, (p_W, p_{\mathrm{tie}}, p_L))$ without adding any clones (100 trials) flips Deviation Ratings in $100\%$ of trials with median jump $33.5\%$ (max $88.5\%$).
On the same resamples, Bradley--Terry flips in $96\%$ of trials with median jump $5.9\%$ ($5.6\times$ smaller amplitude).

\paragraph{Real battle-log split experiment (zero synthetic noise, with sample-reduction control; Figure~\ref{fig:benchmarks}b).}
Without generating any new battles, we take all recorded $\{+1, 0, -1\}$ battles of rank-2 \texttt{gpt-4-1106-preview} against each opponent and randomly partition them into $K \in \{2, 3, 5\}$ equal-sized disjoint aliases (total battles unchanged; alias-vs-alias unobserved: $n=0$ for Bradley--Terry, $\widehat{U}=0$ for Deviation Ratings), measuring shifts on the remaining $m-1$ models over 200 trials.
To separate the clone count $K$ from per-alias sample dilution $n \to n/K$, every trial also runs a \textbf{single-model $n/K$ control} that keeps $K=1$ copy of \texttt{gpt-4-1106-preview} using only one random $1/K$ slice of its real battles.
\begin{itemize}
  \item \textbf{High-N 6 clique} (pre-split $n \ge 100$; battles vs.\ rank-1 split from 134 to $67\times 2$, $45/45/44$, and $27\times 4 / 26$):
  at $K=2$, Deviation Ratings flips $45.5\%$ ($\text{meanJ}=21.0\%$, $\text{medJ}=0.0\%$) vs.\ $22.0\%$ ($\text{meanJ}=10.3\%$, $\text{medJ}=0.0\%$) for the 1-copy control;
  at $K=3$, $74.5\%$ ($\text{meanJ}=35.5\%$, $\text{medJ}=43.3\%$, Top-5 $\text{medJ}=43.3\%$) vs.\ $27.0\%$ ($\text{meanJ}=12.6\%$, $\text{medJ}=0.0\%$);
  at $K=5$, $96.0\%$ ($\text{meanJ}=48.8\%$, $\text{medJ}=49.1\%$, Top-5 $\text{medJ}=49.1\%$) vs.\ $33.5\%$ ($\text{meanJ}=16.8\%$, $\text{medJ}=0.0\%$).
  \item \textbf{Top-13 clique} (pre-split $n \ge 15$): for $K=2, 3, 5$, Deviation Ratings flips $48.0\%$, $81.5\%$, $98.5\%$ with $\text{meanJ}=29.6\%$, $52.4\%$, $61.4\%$ ($\text{medJ}=0.0\%$, $61.1\%$, $62.2\%$; Top-5 $\text{medJ}=0.0\%$, $32.8\%$, $34.3\%$), vs.\ $32.0\%$, $39.5\%$, $43.0\%$ and $\text{meanJ}=18.7\%$, $23.8\%$, $25.5\%$ ($\text{medJ}=0.0\%$ throughout) for the 1-copy control. Because the bimodal jump distribution causes $\text{medJ}$ to step sharply once flip rate passes $50\%$, $\text{meanJ}$ shows directly that $K$-alias splitting produces $2.0$--$2.9\times$ larger shifts than sample dilution alone on High-N~6 ($1.6$--$2.4\times$ on Top-13).
  \item \textbf{Bradley--Terry comparison and baseline caveat.} Optimizing each alias as an independent parameter and centering on the common untouched $m-1$ models, Bradley--Terry shows $0.0\%$ flips and median shift $<0.015\%$ across all conditions (max $0.054\%$ across 1,200 trials), arising solely from second-order curvature across alias estimates (an expected property of its log-likelihood; on the 1-copy $n/K$ control, where data are discarded, Bradley--Terry shifts by $\text{medJ}=1.9$--$5.3\%$ with $6.0$--$71.5\%$ flips). Note also that the observed gap between \texttt{gpt-4-0125-preview} and \texttt{gpt-4-1106-preview} is only $0.61\,\SE_{\mathrm{tri}}$ ($z_1 = 0.61$), so the baseline equilibrium $q=1.000$ is itself a finite-sample realization. Although splitting without replacement induces finite-population dependence rather than Theorem~\ref{thm:minimax}'s independent sampling, it directly demonstrates without synthetic noise that fixed-budget alias splitting triggers large shifts beyond sample dilution.
\end{itemize}

\paragraph{Added-budget trinomial clones and Bradley--Terry comparison (Table~\ref{tab:arena_table2}).}
To test cloning without diluting per-copy sample sizes (added budget $Kn$), we fix the original matrix and add $K$ copies whose battles against each $b \neq \mathrm{src}$ follow $\mathrm{Multinomial}(n_{\mathrm{src},b}, (p_W, p_{\mathrm{tie}}, p_L))$, and whose battles against $\mathrm{src}$ and other copies follow a symmetric trinomial distribution with the clique's mean tie rate $\bar{p}_{\mathrm{tie}}$ and sample count $\mathrm{med}(n_{\mathrm{src},\cdot})$ (100 trials each).
Let $z_1 := \Delta / \SE_{\mathrm{tri}}$.
In low-margin settings, Deviation Ratings jumps $1.5$--$5.2\times$ more than Bradley--Terry ($3.6$--$5.2\times$ for rank-2 \texttt{gpt-4-1106-preview}, $1.5$--$2.0\times$ for rank-4 \texttt{gpt-4-0314}; restricted to Top-5 on Top-13 \texttt{gpt-4-0314} at $K=10$, Deviation Ratings is $11.4\%$ vs.\ Bradley--Terry $11.8\%$).
Bradley--Terry still records $100\%$ flip rates on Top-13 due to tiny gaps among lower-ranked pairs, and its smaller jump amplitude comes at the cost of assuming transitive scalar skills (insensitivity to non-transitive challengers).
On high-margin controls (\texttt{gpt-4-0613} and \texttt{mistral-medium}, $z_1 = 3.91, 5.18$), Deviation Ratings stays at $0.0\%$ while Bradley--Terry shifts by $5.8$--$19.9\%$, matching the expected high-SNR behavior.

\begin{table}[tb]
\centering
\caption{Added-budget trinomial clone injections on Chatbot Arena 55k (100 trials each; High-N~6 has $n \ge 100$, Top-13 has $n \ge 15$, ``hi'' denotes high-margin controls). Single-copy margin ratio $z_1 := \Delta/\SE_{\mathrm{tri}}$; parenthesized values give Top-5 restricted medJ. Low-margin clones trigger jumps $1.5$--$5.2\times$ larger in Deviation Ratings than in Bradley--Terry, while high-margin controls stay at $0.0\%$ in Deviation Ratings and move Bradley--Terry.}
\label{tab:arena_table2}
\scriptsize
\setlength{\tabcolsep}{2.4pt}
\begin{tabular}{@{}llrrrrrr@{}}
\toprule
Clique & Cloned model ($n$, $z_1$) & $K$ & $1-\Phi(z_1)^K$ & Dev flip & Dev medJ (Top-5) & BT flip & BT medJ (Top-5) \\
\midrule
High-N 6 & \texttt{gpt-4-1106-preview} (134, 0.61) & 5 & 79.3\% & \textbf{75\%} & \textbf{32.4\%} (32.4\%) & 83\% & 9.1\% (9.1\%) \\
High-N 6 & \texttt{gpt-4-1106-preview} (134, 0.61) & 10 & 95.7\% & \textbf{94\%} & \textbf{39.9\%} (39.9\%) & 93\% & 11.2\% (11.2\%) \\
Top-13 & \texttt{gpt-4-1106-preview} (134, 0.61) & 5 & 79.3\% & \textbf{76\%} & \textbf{40.3\%} (20.6\%) & 100\% & 7.8\% (7.8\%) \\
Top-13 & \texttt{gpt-4-1106-preview} (134, 0.61) & 10 & 95.7\% & \textbf{95\%} & \textbf{48.7\%} (23.4\%) & 100\% & 10.8\% (10.8\%) \\
Top-13 & \texttt{gpt-4-0314} (17, 0.58) & 5 & 80.6\% & \textbf{72\%} & \textbf{18.6\%} (9.8\%) & 100\% & 9.1\% (7.0\%) \\
Top-13 & \texttt{gpt-4-0314} (17, 0.58) & 10 & 96.3\% & \textbf{95\%} & \textbf{23.5\%} (11.4\%) & 100\% & 15.6\% (11.8\%) \\
Top-13 (hi) & \texttt{gpt-4-0613} (140, 3.91) & 10 & 0.05\% & \textbf{0\%} & \textbf{0.0\%} (0.0\%) & 100\% & 19.9\% (5.9\%) \\
Top-13 (hi) & \texttt{mistral-medium} (156, 5.18) & 10 & $< 0.01\%$ & \textbf{0\%} & \textbf{0.0\%} (0.0\%) & 95\% & 5.8\% (4.8\%) \\
\bottomrule
\end{tabular}
\end{table}

\paragraph{Empirical scale dilemma (Figure~\ref{fig:benchmarks}c).}
Drawing 20 trinomial noisy clones per model across all 13 models (260 clones) and measuring mean squared dissimilarity $D_{\mathrm{clone}}$ against the reference model across the 13 columns yields median $0.0077$ and 90th percentile $0.0204$ (independent clones differ by roughly $2\times$ more).
Meanwhile, distinct pairs across the 13 models reach a minimum dissimilarity of $0.0052$ (Top-5 minimum $0.0367$, median $0.1111$), overlapping $D_{\mathrm{clone}}$.
A fixed bandwidth $\kappa = 10^{-6}$ drives $S_{\mathrm{clone}}$ to nearly $0$ across all trials, but widening $\kappa$ to cover the 90th percentile of clone noise merges nearby distinct models.

\subsection{LiveBench 2024 and 2026: Perturbation Sensitivity in Three-Player General-Sum Games}
\label{sec:livebench}

We test perturbation sensitivity of the 3P general-sum game on public LiveBench \citep{white2024livebench} tables using our unified implementation of~\eqref{eq:affinity}: \texttt{table\_2024\_08\_31.csv} (top $m=14$ models including late-2024 releases $\times$ 18 tasks) and \texttt{table\_2026\_06\_25.csv} (top $m=14$ models $\times$ 23 tasks).
Real LiveBench tasks have heterogeneous sizes ($20$--$102$ items plus partial-credit metrics) and share prompts across models, creating positive cross-model correlation.
Our entrywise perturbations therefore measure solver sensitivity to aggregated score-matrix noise (e.g., paraphrased prompts or independent evaluations) rather than shared-item resampling.

\begin{itemize}
  \item \textbf{Zero-clone perturbations ($m=14$, 20 trials).} Adding independent Gaussian noise to every entry of the LiveBench 2024 table flips 3P Deviation Ratings in $80\%$ of trials at $\SE=0.01$ ($\text{medJ}=23.3\%$, $\text{maxJ}=68.2\%$; Affinity $10^{-6}$: $75\%$, $\text{medJ}=9.3\%$) and $95\%$ at $\SE=0.02$ ($\text{medJ}=33.7\%$, $\text{maxJ}=66.1\%$; Affinity $10^{-6}$: $95\%$, $\text{medJ}=20.7\%$).
  \item \textbf{Adversarial task-clone sweep (Table~\ref{tab:livebench}, Figure~\ref{fig:benchmarks}a).} Adding $K=20$ noisy copies of the task least favorable to the leader (\texttt{coding\_completion} in 2024; \texttt{summarize} in 2026) shifts Uniform mean by $113$--$116\%$ in every row. Both Deviation Ratings and fixed-bandwidth Affinity Entropy ($10^{-6}, 4\times 10^{-6}$) give $0.0\%$ at $\SE=0$, but Affinity($10^{-6}$) jumps to $28.3\%$ at $\SE=0.001$ ($\rho=1.0$), and for $\SE=0.005$--$0.02$ Deviation Ratings jumps $27.6$--$66.7\%$ while fixed-bandwidth Affinity Entropy saturates at $48.1$--$48.6\%$ for both values of $\kappa$. \texttt{Uniform(-0.01, 0.01)} and \texttt{Binomial(50, p)/50} behave similarly.
  \item \textbf{LiveBench 2026 ($m=14 \times 23$).} \texttt{summarize} task clones ($K=20$) at $\SE=0.01, 0.02$ flip Deviation Ratings in $88\%, 100\%$ of trials ($\text{medJ}=20.7\%, 21.8\%$) and Affinity($10^{-6}$) in $88\%$ of trials ($\text{medJ}=43.7\%, 43.8\%$). Cloning the highest-ranked model outside the 6-way top tie under 3P Deviation Ratings, \texttt{gpt-5.5-high} (rank~7 below the 6-way tie at $r=-0.0513$; gap $\Delta=0.0294$, task-marginal norm $\|q_T^*\|_2 = 0.4987$, effective $\SE_{\mathrm{eff}} = 0.0199$, $z_{\mathrm{eff}}=0.722$; note that in this 3P general-sum CCE it retains positive marginal weight despite zero first-stage dual and strictly sub-maximal rating), with $K=8, \SE=0.04$ flips Deviation Ratings in $100\%$ of trials ($\text{medJ}=24.3\%$) and Affinity($10^{-6}$) in $100\%$ of trials ($\text{medJ}=15.2\%$).
\end{itemize}

\begin{table}[tb]
\centering
\caption{Continuous noise sweep on LiveBench 2024 ($m=14$, $K=20$ copies of \texttt{coding\_completion}, exact Eq.~\eqref{eq:affinity}; 8 trials per row, except 1 trial at $\SE=0$ and 10 trials for \texttt{Binomial(50, p)/50}). Uniform mean shifts $113$--$116\%$ in every row. $\bar{S}_{\mathrm{clone}}(10^{-6})$ is the median of the mean kernel similarity between the original task and its 20 clones.}
\label{tab:livebench}
\small
\begin{tabular}{@{}lrrrrr@{}}
\toprule
Noise model & Dev flip & Dev medJ & Aff($10^{-6}$) medJ & Aff($4\times 10^{-6}$) medJ & $\bar{S}_{\mathrm{clone}}(10^{-6})$ \\
\midrule
$\SE = 0.0000$ (exact copy) & 0\% & 0.0\% & 0.0\% & 0.0\% & $1.0\times 10^{0}$ \\
$\SE = 0.0005$ & 0\% & 0.2\% & 2.8\% & 0.2\% & $6.3\times 10^{-1}$ \\
$\SE = 0.0010$ & 0\% & 0.6\% & 28.3\% & 2.4\% & $2.0\times 10^{-1}$ \\
$\SE = 0.0020$ & 50\% & 1.3\% & 48.0\% & 29.8\% & $4.9\times 10^{-3}$ \\
$\SE = 0.0050$ & 88\% & 27.6\% & 48.4\% & 48.3\% & $1.1\times 10^{-10}$ \\
$\SE = 0.0100$ & 100\% & 49.1\% & 48.1\% & 48.1\% & $5.3\times 10^{-40}$ \\
$\SE = 0.0200$ & 100\% & 66.7\% & 48.6\% & 48.6\% & $3.5\times 10^{-126}$ \\
$\SE = 0.0400$ & 100\% & 101.4\% & 50.3\% & 50.3\% & $0.0$ \\
\texttt{Uniform(-0.01, 0.01)} & 100\% & 33.7\% & 48.9\% & 48.9\% & $1.7\times 10^{-17}$ \\
\texttt{Binomial(50, p)/50} & 100\% & 99.1\% & 60.4\% & 60.4\% & $0.0$ \\
\bottomrule
\end{tabular}
\end{table}

\subsection{High-Margin Control Benchmarks and Empirical Stability Map}

Two benchmarks with larger separation margins remain stable:
\begin{itemize}
  \item \textbf{Atari Table~3 (2P, 20 agents $\times$ 53 games).} The exact 2P deviation margin of off-support rank-5 \texttt{ngu} below the 4-way top tie is $\Delta = 0.1122$; with game-marginal norm $\|q_{\mathrm{game}}^*\|_2 = 0.5691$, the effective standard error at $\SE=0.02$ is $\SE_{\mathrm{eff}} = 0.0114$ ($z = 4.593$ at $K=10$). Adding $K=10$ copies clipped to $[0,1]$ (30 trials each) produces $0\%$ flips ($\text{medJ}=0.0\%$) for off-support \texttt{ngu} and \texttt{r2d2(retrace)}, and $0\%$ flips ($\text{medJ}=2.7\%$) even for on-support \texttt{r2d2} ($q=0.062$).
  \item \textbf{Arena-Hard v0.1 (\citealt{li2024arenahard,liu2025reevaluating}; 2P, \texttt{gemini-1.5-pro-api-0514} judge, 24 models $\times$ 433 prompts).} From the 500-prompt benchmark, we drop 67 prompts with missing judgments and build a sign-comparison matrix on the 433 common prompts from single-baseline judgments against \texttt{gpt-4-0314} (including that baseline; note that the top model is also the judge). The leader margin is $\Delta = 0.088$ ($\SE = 0.0372$, $z = 1.100$ at $K=10$), just above the $z=1$ boundary. Against prompt-resampled rank-2 clones (50 trials, $\widehat{U}=0$ against source and other copies), Deviation Ratings flips $0\%$ at $K=5$ ($\text{medJ}=0.0\%$) and $10\%$ at $K=10$ ($\text{medJ}=0.0\%$, $\text{maxJ}=18.4\%$), sitting closer to the boundary than Atari ($z=4.593$, $0\%$ flips).
\end{itemize}

Figure~\ref{fig:benchmarks}d organizes all five benchmarks along $z = \Delta/(\SE_{\mathrm{eff}}\sqrt{2\ln K})$ as an empirical map.
For finite $K$, $1 - \Phi(z\sqrt{2\ln K})^K$ is a smooth crossover rather than a sharp phase transition.
Separately, Affinity Entropy degeneration is governed by $\rho = \SE^2/\kappa$, and 3P task clones depend on equilibrium-support geometry (on-support tasks have $\Delta_T = 0$, though reversing model rankings requires $\SE \ge 0.002$).
Even so, instability is concentrated at $z < 1$ (low-margin Arena and LiveBench), while $z > 1$ (Atari, Arena high-margin controls, and near-boundary Arena-Hard) stays stable.

\section{Limits of Relaxation-Based Mitigations and Design Implications}
\label{sec:mitigations}

A natural reaction to Section~\ref{sec:experiments} is to relax the equilibrium constraints or widen the fixed kernel bandwidth $\kappa = 10^{-6}$ to match the noise variance $\hat{v}$.
Below we test both adjustments and show why neither overcomes the low-SNR limit.

\subsection{Lower-Confidence-Bound (LCB) Relaxation and Shannon Maximum-Entropy Selection}
Relaxing equilibrium constraints to $(U - \epsilon_{\mathrm{LCB}})q \le 0$ with $\epsilon_{\mathrm{LCB},ab} = \SE_{ab}\sqrt{2\ln m}$ and selecting via standard Shannon maximum entropy degrades stability.
On Arena-Hard 2P (rank-2 clones, $K=5, 10$), exact Deviation Ratings flips in $0\%$ and $10\%$ of trials, while naive LCB plus Shannon flips in $60\%$ and $62\%$ of trials.
Even before cloning, $\epsilon_{\mathrm{LCB}} = 0.094$ exceeds the baseline leader margin $0.088$, and widening the feasible set without a clone-invariant prior restores linear clone stuffing through the tie-breaker.

\subsection{Limits of Variance-Scaled Kernels and \texorpdfstring{$\epsilon$}{ε}-CCE Relaxation}
To counter fixed-bandwidth degeneration ($\rho \gg 1$), we tested scaling the kernel bandwidth to the noise variance ($\kappa_m = \max(4\hat{v}, 10^{-6})$, $\kappa_T = \max(8\hat{v}, 10^{-6})$, matching Proposition~\ref{prop:affinity}) and solving the dual $\epsilon$-CCE with $\epsilon = \sqrt{\hat{v}}\sqrt{2\ln C_{\mathrm{eq}}}$ for $C_{\mathrm{eq}} = m+L$ distinct deviation constraints.
In a well-separated mid-SNR setting (LiveBench 2024 with known $\SE=0.01$), this reduces $\text{medJ}$ from $49.1\% / 48.1\%$ to $2.1\%$, although $50\%$ of trials still flip ranks.
On the original matrix, the four representative tasks (\texttt{LCB\_generation}, \texttt{coding\_completion}, \texttt{olympiad}, \texttt{math\_comp}) remain well separated from the other 17 tasks ($\max S_{\mathrm{real}} \le 0.00431 < 0.005$), and the dual variables stay active ($\|\lambda\|_1 = 7.53$ pre-clone, $6.96$ post-clone).
In moderate noise, part of the $\kappa = 10^{-6}$ instability can thus be mitigated by scaling the bandwidth.

At realistic low-SNR noise levels, however, both the scaled bandwidth and the relaxed tolerance fail.
On LiveBench 2024 \texttt{Binomial(50, p)/50} with plug-in variance for known $Q_0=50$ items (pre-clone $\hat{v}=0.004385, \epsilon=0.174$; post-clone median $\hat{v}=0.004556, \epsilon=0.190$), widening $\kappa$ causes severe \emph{over-smoothing} (the four representative tasks reach $\max S_{\mathrm{real}} = 0.669$--$0.883$ against other real tasks, with an overall 18-task maximum of $0.956$), while widening $\epsilon$ triggers complete \emph{dual collapse} ($\|\lambda\|_1 = 0.00$, $\mu^* = t$, $100\%$ flips, $\text{medJ} = 44.9\%$).
On Chatbot Arena Top-13 ($K=5$, 40 paired trinomial trials using the original matrix's median trinomial variance $\hat{v}$), the same adjustment lowers $\text{medJ}$ from $42.0\%$ to $7.2\%$ ($5.9\times$) with active duals ($\|\lambda\|_1 = 2.79$), yet Figure~\ref{fig:benchmarks}c shows that $D_{\mathrm{clone}}$ (90th percentile $0.0204$) overlaps $D_{\mathrm{distinct}}$ (minimum $0.0052$), so bandwidth tuning alone cannot separate clones from nearby distinct models.

\subsection{Scope of Theorem~\ref{thm:minimax} and Evaluation Design Directions}
\label{sec:design}
Across our benchmarks, finite-sample game-theoretic evaluation splits into three empirical regimes: (i)~high-SNR (Atari $z=4.59$, near-boundary Arena-Hard $z=1.10$), where exact equilibrium ratings remain stable; (ii)~well-separated mid-SNR ($D_{\mathrm{distinct}} > D_{\mathrm{clone}}$ with small known noise), where variance-scaled bandwidth and tolerance adjustments help; and (iii)~low-SNR overlap regimes (near-tied Arena pairs, LiveBench 50-question binomial noise), where neither bandwidth tuning nor constraint relaxation prevents collapse, and in symmetric 2P zero-sum pairwise comparisons Theorem~\ref{thm:minimax} and Corollary~\ref{cor:budget} establish an information-theoretic barrier to uniformly accurate point estimation of true equilibrium ratings from a non-adaptive fixed budget of i.i.d.\ observations.

Practical responses to this barrier are not interchangeable parallel options; they have distinct roles and ordering dependencies.
Although Corollary~\ref{cor:budget} assumes non-adaptive uniform budget allocation, concentrating samples near the decision boundary via Active Evaluation \citep{lanctot2026active} is effective primarily for pruning distant, clearly inferior candidates.
When $K$ clones cluster near rank~2, any procedure observing only i.i.d.\ pairwise comparisons still faces a $K$-dependent verification burden to rule out each copy as a genuine challenger.
Indeed, in the fixed-budget synthetic experiments of \citet{lanctot2026active} (Appendix~C.2, Table~8), randomly adding eight slightly perturbed clones increases ranking error across all nine methods directly comparable to their Table~2---including adaptive equilibrium-guided selectors (\texttt{BatchMaximalLotteries}, \texttt{BatchNashAvg}) and bandit baselines (\texttt{BasicUCB}), even noting that doubling the candidate count also introduces sample dilution.
In practice, addressing this barrier requires action along two axes:
\begin{enumerate}
  \item \textbf{Deduplicate using auxiliary information first, then apply Active Evaluation:} use structure outside the i.i.d.\ comparison model---such as model or task provenance and cross-model response correlations on shared prompts---to collapse the effective candidate count $K$, and apply Active Evaluation only to the remaining non-redundant near-boundary pairs.
  \item \textbf{Revise the estimand or output format:} alongside or independently of the above, replace discontinuous $0$-CCE point ratings with a continuous, regularized estimand, or report confidence intervals and partial orders that make statistical unidentifiability explicit (without removing the underlying information deficit).
\end{enumerate}

\section{Conclusion}

Exact clone invariance under complete information does not guarantee statistical clone robustness under finite-sample noise.
Even on symmetric 2P zero-sum games with a unique minimax strategy, equilibrium ratings fail uniform continuity (ruling out uniform consistency even for three fixed models), and i.i.d.\ pairwise comparisons face an information-theoretic lower bound of $n = \Omega\big(\frac{\sigma^2\ln K}{(\Delta+\Delta')^2}\big)$ (Gaussian) and $n = \Omega\big(\frac{(s^2-\Delta^2)\ln K}{s(\Delta+\Delta')^2}\big)$ (trinomial with ties) per pair, or $B_{\mathrm{tot}} = \Omega\big(\frac{K\ln K}{(\Delta+\Delta')^2}\big)$ under non-adaptive uniform budget allocation at fixed variance and tie rate.
Our five-benchmark study, including zero-synthetic-noise battle-log splits on Chatbot Arena 55k, shows that simple constraint relaxation and bandwidth tuning do not bypass the low-SNR barrier; robust AI leaderboards require evaluation designs that combine auxiliary provenance or item-level deduplication with active sampling, continuous regularized targets, and uncertainty quantification.

\section*{Acknowledgment}
Antigravity assisted with the English translation, manuscript editing, and preparation of the verification and figure-generation scripts. The author takes full responsibility for all content, mathematical proofs, and empirical results in this paper.

\bibliographystyle{plainnat}
\bibliography{references}

\end{document}